# Cryogenic refrigeration and specimen thermalisation: From cooling power to reliable low-temperature measurements

E.Yu. Beliayev[*], A.V. Terekhov

B. Verkin Institute for Low Temperature Physics and Engineering
of the National Academy of Sciences of Ukraine, Kharkiv, Ukraine.

* beliayev@ilt.kharkov.ua

**Abstract**

This review examines modern cryogenic refrigeration techniques and the experimental factors governing specimen thermalisation, with particular emphasis on cooling power under operating loads, thermal stability, mechanical vibrations and parasitic heat inputs. Thermal interfaces, specimen mounting, cryogenic heat switches, thermal anchoring of measurement leads, electromagnetic filtering and radiation shielding are considered in relation to their influence on experimental conditions. Particular attention is given to local thermometry, electron–phonon energy transfer and the distinction between thermal and nonthermal effects in electronic transport measurements. Experimental studies illustrate how inadequate thermal coupling, local overheating and external disturbances may affect the interpretation of low-temperature phenomena. Based on these studies, a diagnostic framework is formulated that links observed experimental discrepancies to controlled measurements and establishes the limitations of the resulting thermal interpretation. The review emphasises the importance of verifying the thermal state of the specimen rather than relying solely on the nominal temperature of the refrigeration system.

## 1. From the cold stage to the measurement

Consider three diagnostic situations that may arise during four-terminal resistance measurements in a cryostat. First, adding measurement wiring increases the thermal load on the coldest stage, raising its steady-state temperature. Second, in dry cryostats employing cyclic mechanical coolers, such as Gifford–McMahon or pulse-tube refrigerators, periodic vibrations and temperature fluctuations may occur even when the mean stage temperature remains stable. These disturbances may produce a voltage component at the cryocooler operating frequency. Third, the measured resistance may approach a plateau despite continued cooling of the cold stage. Each observation calls for a different diagnostic test: a calibrated heater measurement to quantify the additional heat load from the wiring; synchronous measurements of voltage, temperature and mechanical motion to distinguish thermal modulation from vibration-related pickup; and a local thermometer with sufficient sensitivity within the relevant temperature range to determine whether the sample tracks the cold-stage temperature. The cold-plate temperature alone cannot distinguish among these effects.

The temperature indicated by a cryostat thermometer does not necessarily represent the temperature of the specimen. Between the cold stage and the sample lie thermal contacts, mounting components, and measurement leads, each of which may introduce additional thermal resistance or parasitic heat loads. This review follows the thermal path from the cold plate to the specimen, with particular attention to the experimental methods used to identify and quantify these effects.

This focused methodological review is intended primarily for experimental physicists and engineers concerned with specimen cooling and the reliability of low-temperature measurements. Particular emphasis is placed on experiments in the microkelvin, millikelvin and liquid-helium temperature regimes, while higher temperatures are considered where relevant to precooling, thermal connections and instrumentation. Rather than attempting an exhaustive survey of cryogenic equipment or thermophysical properties, we examine selected experimental studies in which the location of applied power, the sensing location and the consequences of controlled modifications of the experimental configuration are documented. Our discussion draws on standard texts on low-temperature experimental techniques [1,2], and reviews of thermal contact resistance in pressed copper joints [3], cooling of nanoelectronic devices below 10 mK [4] and mesoscopic thermometry and refrigeration [5]. Manufacturers’ specifications are used to characterise the operating conditions of particular refrigerator models, rather than to infer the temperature actually reached by the specimen.

The principal thermal links between the cold stage and the specimen are illustrated in Fig. 1, together with two complementary approaches to diagnosing thermal bottlenecks. Section 2 compares refrigeration methods under experimental loads (Table 1). Section 3 examines the effects of mechanical vibrations, temperature fluctuations and stray radiation on experimental measurements. Sections 4–6 discuss heat transfer through mounting interfaces and electrical leads, electromagnetic filtering and local thermometry. Section 7 illustrates how thermal and nonthermal effects can be distinguished in electronic transport measurements on thin films, metallic wires and point contacts. Section 8 brings these considerations together in a diagnostic framework linking observed experimental discrepancies to controlled measurements and the limits of their interpretation (Table 6).

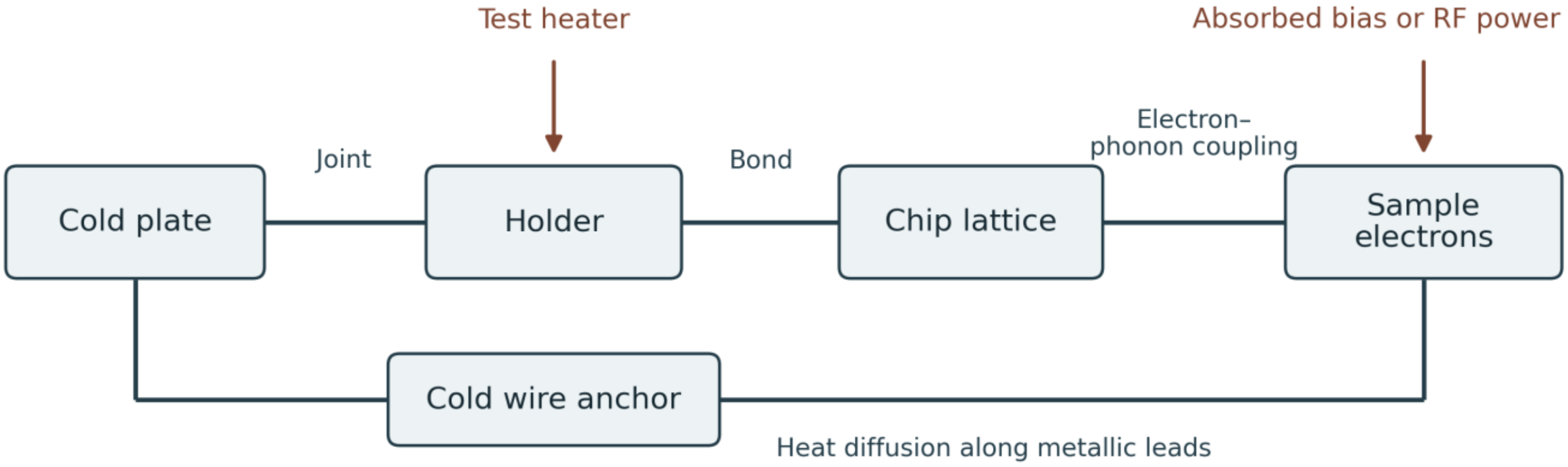

**Fig. 1**. Schematic representation of thermal pathways in a wired sample assembly. Solid lines indicate thermal links. Electrical leads may provide a heat-removal path for the sample electrons when properly thermalised to a cold metallic reservoir, but may also introduce parasitic heat. Two complementary diagnostic methods are illustrated: controlled heating of the sample holder to probe its thermal connection to the cold stage, and Joule heating of the specimen under electrical bias to investigate heat removal from the specimen itself. Comparing the resulting thermal responses can help identify the location of a thermal bottleneck.

## 2. Refrigeration under the experimental load

### Helium baths and two-stage cryocoolers

A liquid $^4He$ bath at atmospheric pressure provides a temperature reservoir near 4.2 K. Pumping reduces the vapour pressure and hence the saturation temperature. A sample immersed in liquid helium exchanges heat directly with the liquid across its wetted surfaces, although the heat transfer is limited by the thermal resistance of the solid–liquid interface. For a specimen located in vacuum, heat is removed primarily through its mechanical mounting and electrical leads, even when the surrounding cryostat walls are cooled by the helium bath. A pumped $^3He$ evaporation stage extends this approach into the subkelvin temperature range, typically reaching temperatures around 0.3 K. At progressively lower temperatures, the decreasing saturated vapour pressure, together with the finite effective pumping speed, limits the evaporation rate and hence the available cooling power [1].

A two-stage Gifford–McMahon (GM) or pulse-tube (PT) cryocooler can provide refrigeration near 4 K without a liquid-helium bath [6]. In a GM cooler, a reciprocating mechanical displacer controls the movement of helium between the warm and cold ends of the cold head. A PT cooler has no mechanical displacer at the cold end. The required phase relationship between pressure and oscillating helium mass flow is established by the flow impedance at the warm end of the pulse tube. For practical applications, the relevant parameter is the cooling power available under the combined thermal loads on both stages, rather than the nominal minimum temperature. For example, the Sumitomo RDK-415D2 provides a rated cooling power of 1.5 W at 4.2 K on the second stage, while its first stage gives 35 W at 50 K with a 50 Hz mains supply [7]. The Cryomech PT415 is specified at 1.5 W at 4.2 K with 40 W at 45 K on the first stage [8]. Since these specifications refer to different first-stage temperatures, they cannot be directly compared. Moreover, the cooling powers of the two stages are interdependent, with each depending on the operating temperatures of both stages. Therefore, a reliable comparison of cryocooler performance requires consideration of the corresponding two-dimensional cooling-capacity maps rather than nominal cooling powers alone. In an operating cryostat, radiation shields, mechanical supports, electrical leads, and gas precooling circuits impose additional thermal loads that affect the temperatures actually achieved. Both types of cryocoolers may also introduce periodic thermal and mechanical disturbances, whose consequences for experimental measurements are discussed in Section 3.

Krinner et al. investigated the cooling performance of a dilution refrigerator equipped with two PT420 cryocoolers [9]. With circulation of the dilution mixture stopped, they measured the steady-state temperatures of the 4 K and 50 K plates under nine combinations of applied heater powers (Fig. 2). The manufacturer's combined ratings for the two cold heads were 3.6 W at 4.2 K and 100 W at 45 K, whereas the available cooling powers inferred for the installed plates were only 1.5 W and 30 W at the corresponding temperatures. The authors suggested that the discrepancy at 4.2 K arose primarily from the temperature drop between the cold heads and the plate, while the reduced cooling capacity at 45 K was mainly associated with radiative heat loading of the 50 K shield. Heat conduction through structural supports also contributed to the loads on both stages. The thermal coupling between the two stages is particularly evident in Fig. 2. With the heater on the 4 K plate switched off, increasing the heating power applied to the 50 K plate from 0 to 50 W raised the temperature of the 4 K plate by approximately 0.4 K. These results demonstrate the importance of characterising the cooling performance of an assembled cryostat under simultaneous thermal loads on both stages.

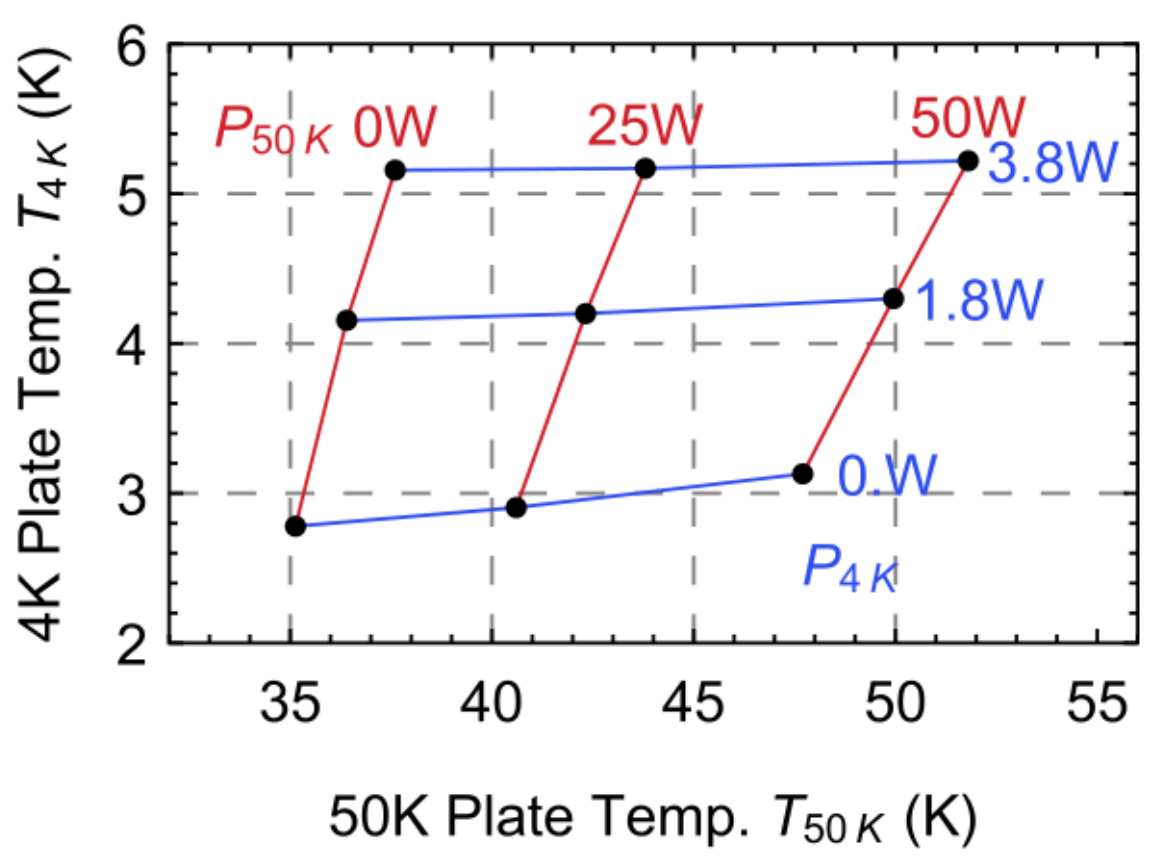

**Fig. 2**. Steady-state temperature responses of the 4 K and 50 K plates in a dilution refrigerator equipped with two PT420 cryocoolers. Each point represents a measured pair of plate temperatures for a specified combination of applied heater powers. Red lines connect operating points at constant heater power on the 50 K plate, while blue lines connect points at constant heater power on the 4 K plate. The corresponding heater powers are indicated in the same colours. Reproduced (cropped) from Fig. 14 of Krinner et al. [9]. © The Authors 2019. Licensed under CC BY 4.0.

Cooling a stationary stage and liquefying a continuous stream of helium impose different thermal loads on a cryocooler. In the latter case, the incoming gas must be precooled and condensed. Schmidt-Wellenburg and Zimmer demonstrated helium liquefaction using a GM cryocooler rated at 1.5 W at 4.2 K, with a compressor consuming 6.5 kW and heat exchangers for precooling the gas [10]. They measured a maximum liquefaction rate of 83.9 g/h at an inlet pressure of 2.25 bar. After accounting for the time required to cool the collected liquid to 4.2 K at 1 bar and correcting for the influence of the radiation shield, the authors obtained a net liquefaction rate of 67.7 g/h, corresponding to approximately 0.54 L/h of liquid helium. This example illustrates why the performance of a helium liquefier should be characterised by its net liquefaction rate under specified operating conditions, rather than by the nominal cooling power of the cold head alone. Cryocooler-based helium liquefaction may be particularly relevant to laboratories seeking to reduce their dependence on external liquid-helium supplies and centralised liquefaction infrastructure [10].

## Sorption and dilution stages below one kelvin

In a single-shot $^3He$ sorption refrigerator, the sorption pump is first heated to release adsorbed $^3He$ gas, which is then condensed and collected in the evaporator. As the pump cools, the activated carbon adsorbs $^3He$ vapour, reducing the pressure in the evaporator. The resulting evaporation of liquid $^3He$ removes heat from the evaporator and the attached experimental assembly. Although the condensed liquid constitutes a finite cooling inventory, the actual hold time may also be limited by other components of the system. Fan et al. investigated a GM-precooled sorption refrigerator employing a pumped $^4He$ bath near 1.2 K for $^3He$ condensation [11]. Without an applied thermal load, the refrigerator reached a minimum temperature of 287 mK and maintained 290 ± 2 mK for 43 h, with the hold time limited by depletion of the 0.8 L $^4He$ bath rather than the $^3He$ inventory. Installation of the heater leads alone increased the minimum temperature by approximately 7 mK owing to the additional parasitic heat input. Subsequent heater measurements yielded a net cooling power of 2.5 µW at 300 mK. At an applied load of 10 µW, corresponding to a higher evaporator temperature on the cooling-power curve, a hold time of 22 h was reported [11]. This example demonstrates how both the measurement wiring and the applied thermal load affect the operating characteristics of a single-shot refrigerator.

Unlike a single-shot sorption refrigerator, a circulating $^3He$–$^4He$ dilution refrigerator provides continuous cooling as $^3He$ crosses from the concentrated to the dilute phase in the mixing chamber [12]. In the low-temperature limit, the ideal cooling power approaches $84 \cdot \dot{n}_3 T^2$ when the incoming concentrated $^3He$ reaches the mixing-chamber temperature $T$, where the coefficient is expressed in $J \cdot mol^{-1} \cdot K^{-2}$ and $\dot{n}_3$ is the molar flow rate in mol/s. A warmer incoming stream reduces the available cooling power, while parasitic heat inputs further limit the external load that can be supported. At 20 mK, Krinner et al. measured cooling powers of 13 and 19 µW at circulation rates of 0.69 and 1.0 mmol/s, respectively [9]. The corresponding ideal estimates are 23.2 and 33.6 µW, so the measured values were approximately 56% of the ideal values in both cases. This comparison characterises the installed system under the specified operating conditions but does not, by itself, distinguish imperfect precooling from parasitic heat loads.

In the installation of Krinner et al., 66 radio-frequency lines raised the mixing chamber temperature from $6.1 \pm 0.1$ to $8.4 \pm 0.2$ mK. The authors inferred a passive input of $1.4 \pm 0.2$ µW from heating curves [9]. The change occurred before application of a signal to the device. An important experimental precaution was to restore the original $^3He$ circulation rate by adjusting the heater power applied to the still. Otherwise, changes in the circulation rate would also modify the cooling power of the mixing chamber, complicating the determination of the additional heat load introduced by the wiring [9]. Repeating the stage calibration after installing the wiring harness establishes the remaining capacity for the experiment and provides a reference for assessing an extra load when readout is enabled.

## Adiabatic demagnetisation and the time available for measurement

Magnetic cooling introduces a different sequence. An electronic paramagnet or a nuclear stage is magnetised while coupled to a heat sink. Once the heat of magnetisation has been removed, a heat switch isolates the refrigerant and the field is reduced. For an ideal paramagnetic system undergoing adiabatic demagnetisation, the initial and final spin temperatures are related to the corresponding magnetic fields by $\frac{T_f}{T_i} = \frac{B_f}{B_i}$, where $T_i$ and $T_f$ are the initial and final spin temperatures, and $B_i$ and $B_f$ are the initial and final magnetic fields, respectively. Within a simplified model accounting for an effective internal magnetic field $b$, this relation becomes $\frac{T_f}{T_i} = \sqrt{\frac{B_f^2+b^2}{B_i^2+b^2}}$. These relations describe the idealised cooling of the spin subsystem rather than the actual temperature attained by the specimen. In nuclear demagnetisation the nuclear spins provide the cold reservoir. Cooling an electronic device also requires heat transfer from its electrons to that reservoir. A nuclear temperature inferred from a field ratio alone establishes neither the electron temperature nor the duration for which it can be maintained [1,4].

An adiabatic demagnetisation refrigerator (ADR) employing a paramagnetic salt can maintain a constant operating temperature by progressively reducing the magnetic field as heat is absorbed. The Soft X-ray Spectrometer aboard the Hitomi observatory employed a three-stage ADR. In cryogen mode, two of its three stages maintained the detector array at 50 mK using a superfluid helium bath as the heat sink [13]. As the temperature of the helium heat sink decreased from 1.4 to 1.125 K, the hold time increased, eventually approaching 48 h. Regeneration of the refrigerator required about 45 min, followed by an additional 20–25 min for thermal equilibration of the detector assembly. The authors attributed the relatively slow equilibration partly to the anomalously large heat capacity of stainless-steel fasteners below 100 mK and the low thermal conductivity of the detector frame. Although the refrigeration cycle and thermal equilibration time implied an observing efficiency of approximately 97.5%, the detector array satisfied both the operating temperature of 50 mK and the required temperature stability of 2.5 µK rms for only about 76% of the time. The additional loss of observing time was associated primarily with disturbances induced by high-energy particles during passages through the South Atlantic Anomaly [13]. This example illustrates the distinction between the nominal hold time of a refrigerator and the time actually available for measurements within specified experimental tolerances.

Sarsby et al. combined on-chip and off-chip nuclear demagnetisation cooling, employing indium cooling fins integrated into a Coulomb-blockade thermometer and external indium leads as nuclear refrigerants [14]. The choice of indium was motivated by its strong electron–nuclear thermal coupling: the ratio of the nuclear heat-capacity coefficient to the Korringa constant ($\alpha/\kappa$), which governs electron–nuclear heat transfer at a given magnetic field and temperature ratio, is approximately 60 times larger than for copper [4,14]. This enables efficient heat transfer from the electrons to the nuclear spin subsystem. The device was precooled to an electron temperature of 13 mK over 164 h in a magnetic field of 12 T [14]. After opening the heat switch, the magnetic field was reduced to 0.1 T. The minimum electron temperature inferred from the conductance of the thermometer was 421 ± 35 µK, averaged over one hour. The electron temperature remained below 700 µK for 85 h, after which mechanical vibrations associated with cryogenic liquid transfer caused rapid warming of the device. Beyond demonstrating the effectiveness of combining local nuclear refrigeration with cooling of the electrical connections, this experiment illustrates the distinction between the minimum achievable electron temperature, the time required for experimental preparation, and the duration of operation below a specified temperature.

In contrast to the wet cryostat used by Sarsby et al., Samani et al. demonstrated submillikelvin electron cooling in a pulse-tube-precooled dilution refrigerator, employing copper for both on-chip and off-chip nuclear refrigeration [15]. The nuclear-cooled copper enclosure, contact pads and external refrigeration stages provided a low-temperature environment for the device. After approximately five days of precooling at 9 T, the electron temperature reached 8.6 mK before demagnetisation to 50 mT. The minimum electron temperature inferred from the conductance of a gate Coulomb-blockade thermometer (gCBT) was 224 ± 7 µK, and the device remained below 300 µK for more than 27 h. Redesigning the sample holder and replacing loosely suspended wires in the magnetic field with thicker, mechanically rigid conductors reduced the inferred parasitic heat load by approximately an order of magnitude. Analysis of the warm-up curves yielded heat leaks as low as 0.5 nW per mole of on-chip copper, corresponding to 2.8 aW per metallic island. Measurements at different final magnetic fields revealed a field-independent contribution of approximately 0.47 nW/mol and an additional contribution proportional to the square of the final magnetic field. The latter dependence was consistent with eddy-current heating induced by mechanical vibrations in a nonuniform magnetic field [15]. These results illustrate the importance of mechanical stability and suppression of parasitic heat loads in nuclear refrigeration of nanoelectronic devices.

Table 1 summarises representative operating temperatures, cooling powers and hold times of the refrigeration systems discussed above. For experiments requiring extended measurement periods, the usable operating time is determined not only by the refrigeration cycle but also by the time required for thermal equilibration of the specimen and the subsequent stability of its temperature.

**Table 1. Operating temperatures, cooling powers and available measurement times for selected refrigeration systems.**

| Cooling method | Temperature and load at the stated location | Operating time, disturbances and design constraints |
| --- | --- | --- |
| Liquid $^4He$ bath [1] | Near 4.2 K at 1 atm. Evaporation carries the applied load. | Boil-off sets time between fills. Pumped operation also depends on pumping conductance. |
| Two-stage GM [7,10] | RDK-415D2 rated 1.5 W at 4.2 K and 35 W at 50 K (50 Hz). | Continuous with compressor. Check displacer vibration at the installed holder. |
| Two-stage PT [8,9] | PT415 rated 1.5 W at 4.2 K and 40 W at 45 K. Measure both installed plates under load. | Continuous with compressor. Pressure oscillations can move the stage and its leads. |
| $^3He$ sorption [11] | 287 mK unloaded. Heater test gave 2.5 µW at 300 mK. | Single-shot operation. The reported 43 h at 290 ± 2 mK was measured without applied load. |
| $^3He$–$^4He$ dilution refrigeration [9,12] | Mixing-chamber cooling powers of 13 and 19 µW at 20 mK for $^3He$ flow rates of 0.69 and 1.0 mmol/s, respectively. | Continuous operation. Compare cooling curves before and after wiring at the same $^3He$ circulation rate. |
| Electronic ADR [13] | Hitomi detector array regulated at 50 mK with a helium heat sink. | Cyclic operation. Hold time approached 48 h. The required temperature stability of 2.5 µK rms at 50 mK was achieved for approximately 76% of the time. |
| Nuclear demagnetisation [14,15] | Electronic minima of 421 ± 35 and 224 ± 7 µK in two devices. | 85 h below 700 µK and 27 h below 300 µK, respectively. Motion and lead heat leaks affect hold time. |

## Cryogenic heat switches

Cryogenic heat switches provide a controllable thermal connection between different temperature stages. In adiabatic demagnetisation refrigerators, they couple the magnetic refrigerant to a heat sink during magnetisation and thermally isolate it during demagnetisation. Other applications include sorption refrigeration, precooling of dilution refrigerators and rapid sample exchange. Depending on their operating principle, heat switches may exploit mechanical contact, gas-mediated heat transfer, changes in electronic thermal conductivity, or fluid circulation [16,17].

Mechanical heat switches establish and interrupt contact between metallic surfaces. Their closed-state thermal conductance depends on the surface condition and clamping force. Melcher and Timbie demonstrated a stepper-motor-actuated switch providing 5.04 mW/K at 4 K, with an actuation time of approximately 15 s and an estimated motor dissipation of 1.2 W during actuation [18].

Gas-gap heat switches control thermal conductance by varying the pressure of an exchange gas. In active designs, this is commonly achieved through adsorption and desorption of helium on a temperature-controlled getter, whereas passive designs exploit temperature-dependent adsorption or condensation without external actuation. Kimball et al. reported passive gas-gap switches with transition temperatures ranging from 0.16 to 10 K [19]. Poole et al. employed differential thermal contraction to obtain narrow gas gaps, enabling the sample position in a cryogen-free dilution refrigerator to reach temperatures below 20 mK within 3.5 h after loading a room-temperature sample [20].

Superconducting heat switches exploit the strong suppression of electronic thermal conductivity in the superconducting state. A sufficiently strong magnetic field restores the normal state and establishes a high-conductance thermal link. Butterworth et al. obtained an ON/OFF thermal conductance ratio of approximately $2 \times 10^6$ at 50 mK using high-purity aluminium, with a normal-state thermal conductance corresponding to a Wiedemann–Franz equivalent electrical resistance of only 3 nΩ [21]. The authors also investigated eddy-current heating by varying the magnetic field at a rate of 0.03 mT/s while maintaining the switch in the superconducting state. The inferred dissipation was approximately 1 nW, illustrating the need to include magnetic-field ramping in the thermal budget of microkelvin refrigeration systems. Magnetoresistive heat switches exhibit the opposite response to an applied magnetic field. Bartlett et al. obtained a thermal conductivity ratio of $1.75 \times 10^4$ between zero field and 1.8 T at 1.5 K in high-purity tungsten [22].

Alternative designs exploit fluid circulation. May et al. demonstrated an active convective $^4He$ heat switch with closed- and open-state thermal conductances of approximately 50 and 0.4 mW/K, respectively [23]. Gravity-assisted passive thermosiphon switches have also been investigated for integrated magnetic and dilution refrigeration systems [24].

The switching ratio alone is insufficient to characterise a heat switch. Rapid sample exchange primarily requires high closed-state conductance and short cooldown times, whereas nuclear refrigeration places particularly stringent requirements on residual heat leakage in the open state. In sorption refrigerators, reliable cyclic operation and compatibility with the regeneration temperature range are essential. For experiments involving magnetic fields, the field dependence of the switch characteristics must also be considered. Actuation-induced heat dissipation and subsequent thermal equilibration may further limit the usable measurement time.

## 3. Mechanical vibrations, temperature fluctuations and stray radiation

Even under nominally steady-state cooling conditions, mechanical cryocoolers may introduce vibrations and temperature fluctuations, causing additional heat dissipation, parasitic electrical signals, or direct perturbations of the specimen.

Tomaru et al. measured maximum vertical cold-head accelerations of approximately 10 and 0.1 $m/s^2$ for GM and PT cryocoolers of the nominal 4 K class, respectively [25]. However, the corresponding peak-to-peak displacements of the cold stages relative to the heads at 1 Hz were 24 and 14 µm. The authors attributed the comparable stage displacements to periodic elastic deformation of the cylinders or pulse tubes under oscillating helium pressure. Thus, a hundredfold difference in the maximum cold-head acceleration corresponded to less than a twofold difference in the relative displacement of the cold stages. For vibration-sensitive experiments, the mechanical motion should therefore be characterised at the specimen holder, within the relevant frequency range and relative to the appropriate mechanical reference.

In a GM-precooled dilution refrigerator, Guan et al. reduced the mixing-chamber temperature from 36 to approximately 15 mK by adjusting the cold-head position and mechanical coupling, and subsequently to approximately 12 mK using air springs and honeycomb rubber damping elements [26]. Flexible copper braids and their supporting structures were identified as a likely dominant path for vibration transmission, highlighting the competing requirements of high thermal conductance and low mechanical stiffness.

Voltage fluctuations at the cryocooler operating frequency may arise from electromagnetic induction in moving measurement leads, temperature-dependent specimen resistance under electrical bias, or cable microphonics. A useful diagnostic procedure is to record the voltage and local temperature synchronously with the cryocooler cycle at equal and opposite bias currents. For an Ohmic specimen, a small temperature oscillation produces a voltage modulation $\delta V \approx I(\partial R/\partial T)_B \delta T$, which reverses sign upon current reversal. Additive pickup independent of the bias current retains its sign. Comparing the amplitude and phase of the current-odd voltage component with those predicted from the measured temperature oscillations provides a further test of the thermal origin of the signal, provided that the thermometer has sufficient sensitivity and bandwidth.

Dubuis et al. developed a passive thermal damper comprising lead discs, copper ribbons and stainless-steel spacers, allowing largely independent adjustment of heat capacity and thermal conductance [27]. In their GM-based system, peak-to-peak temperature fluctuations at the sample stage were reduced to approximately 1 mK near 4 K and fell below the experimental resolution of 0.1 mK above 10 K. Meanwhile, the cold-head temperature oscillations reached approximately 1 K near 30 K. This improvement increased the initial cooldown time from 1.3 h to less than 2.5 h, while the minimum sample-stage temperature under a single-sample load was 3.4 K, approximately 0.4 K above the cold-head temperature.

Taupin et al. observed electromagnetic disturbances in a PT-based cryomagnetic system that increased substantially with applied magnetic field and occurred at frequencies extending from the cryocooler operating frequency of 1.7 Hz to several hundred kilohertz [28]. These disturbances had little effect on quasi-DC resistance measurements using a nanovoltmeter but affected the stability of a DC SQUID, presumably because of interference near its modulation frequency (approximately 500 kHz). For individual measurements lasting approximately 90 s, the measurement uncertainty increased appreciably above 6 T. However, for measurement durations of approximately 1000 s, comparable uncertainties were obtained at 5 and 10 T. Measurements of a 100 Ω resistance standard against a quantum Hall resistance standard achieved parts-per-billion relative uncertainty. Thus, the impact of cryocooler-induced disturbances depends not only on their amplitude and spectral distribution but also on the detection scheme and measurement duration.

Mechanical disturbances may also drive the specimen out of thermal equilibrium. Using qubit readout synchronised with vibration measurements, Kono et al. found that operation of a PT cryocooler at approximately 1.4 Hz increased the first excited-state population of a superconducting transmon qubit from 0.12% to 1.25%, with the second excited-state population reaching 0.15% [29]. The effective temperatures inferred from the population ratios of the ground and first excited states and of the first and second excited states were 53 and 102 mK, respectively. This discrepancy demonstrates that the observed populations could not be described by a single equilibrium temperature. Controlled mechanical shocks reproduced the excitation effect with the cryocooler switched off, although the microscopic coupling mechanism remained unresolved.

De Wit et al. implemented a multistage mechanical low-pass filter comprising spring-supported copper masses interconnected by flexible braided copper heat links [30]. The suspended platform reached 10.5 mK with the mixing chamber at 8 mK, but its available cooling power at 100 mK was 113 μW, approximately one seventh of that available at the mixing chamber at the same temperature. Finite-element simulations indicated that the copper braids, rather than their welded connections, were the dominant thermal resistance. With vibration isolation, the effective motional temperature of a 3 kHz cantilever approached 20 mK, whereas without isolation it occasionally exceeded 1.5 K.

Another source of nonequilibrium excitations is stray thermal radiation penetrating through shield apertures, seams and electrical feedthroughs. In aluminium well below its superconducting transition temperature, photons with frequencies above approximately 88 GHz ($h\nu > 2\Delta$) can break Cooper pairs, making even radiation from the 4 K stage detrimental to device performance. Barends et al. varied the temperature of the nominal 4 K stage from 3 to 23 K while maintaining the sample stage below 150 mK [31]. Nested shields with infrared-absorbing coatings increased the unloaded quality factor of the same resonators from approximately $10^5$ to $2 \times 10^6$ and eliminated its measurable dependence on the cryostat temperature. Absorptive coatings proved more effective than tight mechanical fitting of the outer shield. Removing the coated outer shield also reduced the energy relaxation time of a superconducting phase qubit from 450 to 120 ns. These results demonstrate the importance of radiative isolation in addition to thermal anchoring and electrical filtering.

The results of Guan et al. [26] and de Wit et al. [30] illustrate two competing requirements in the design of flexible thermal links. Copper braids may constitute a major transmission path for mechanical vibrations while simultaneously limiting heat transfer to the refrigerated platform. Both the vibration spectrum at the specimen holder and the temperature difference across the thermal link under a known heat load should therefore be measured. Similarly, the effectiveness of electromagnetic and radiative shielding should be assessed through the response of the actual measurement circuit or specimen. The relevant performance criteria ultimately depend on the operating temperature, applied magnetic field, measurement bandwidth and required experimental sensitivity.

## 4. Thermal interfaces from the plate to the mounted chip

### Liquid–solid and solid–solid interfaces

The temperature difference between the cold stage and the specimen may arise from both the finite thermal conductivity of the connecting materials and thermal resistance at their interfaces. At a helium–solid interface, the temperature discontinuity associated with heat transfer is known as the Kapitza temperature jump. The corresponding area-specific thermal boundary resistance is strongly temperature-dependent and sensitive to the interface condition, as discussed by Swartz and Pohl within the framework of the acoustic and diffuse mismatch models [32].

For small temperature differences across the interface, the Kapitza thermal resistance $R_K$ and the corresponding area-specific thermal boundary resistance $r_K$ are defined as $R_K = \frac{\Delta T}{\dot{Q}_K}$, $r_K = AR_K$, where $\Delta T$ is the temperature difference across the interface, $\dot{Q_K}$ is the heat flow rate, and $A$ is the interfacial area. In the conventional low-temperature acoustic mismatch approximation, the area-specific Kapitza resistance follows the temperature dependence $r_K \propto T^{-3}$.

For a finite temperature difference across the interface, the corresponding heat flow rate can be expressed as

$$\dot{Q}_K = \beta A(T_1^4 - T_2^4), \tag{1}$$

where $T_1$ and $T_2$ are the temperatures on the two sides of the interface and $\beta$ is an interface-dependent heat-transfer coefficient. In the limit of small temperature differences, Eq. (1) yields a differential thermal conductance $G_K = 4\beta A T^3$ and an area-specific thermal boundary resistance $r_K = 1/4\beta T^3$. Deviations from this idealised behaviour may occur at real interfaces.

Sintered silver heat exchangers increase the contact area between the metal and liquid helium at millikelvin temperatures. Cousins et al. investigated thermal resistance between sintered silver and a saturated dilute $^3He$–$^4He$ solution at 5–150 mK [33]. They observed a thickness-dependent crossover from an approximately $T^{-1.5}$ dependence at higher temperatures to a $T^{-3}$ dependence at lower temperatures. Accounting for the finite thermal conductivity of the liquid within the pores yielded a characteristic heat-transfer length of approximately 1 mm at 8 mK for the fine-grained sinter. Thus, increasing the nominal surface area does not necessarily produce a proportional increase in heat-exchanger conductance.

For mechanically assembled metallic joints, thermal conductance depends on surface preparation, contact geometry and mechanical preload, which may change during cooldown because of differential thermal contraction [34]. Schmitt et al. investigated bolted copper connections over the temperature range from 60 mK to 26 K using two heaters and a single thermometer to reduce calibration uncertainties [35]. At an estimated clamping force of 3 kN per screw, the conductances of gold-plated and citric-acid-passivated joints followed power laws with temperature exponents of 1.11 and 1.43, respectively, yielding approximately 116 and 37 mW/K per screw at 1 K. The lowest measurement temperatures were 60 mK for the gold-plated joints and 270 mK for the passivated joint, which should be taken into account when extrapolating these empirical relations to lower temperatures.

Valois et al. investigated pressed gold-plated copper contacts at temperatures of 8–20 K and pressures of 1.11–32.70 MPa [36]. Using two thermometers on each side of the joint, they extrapolated the temperature profiles to the contact plane, accounting for bulk temperature gradients, parasitic heat flow through the fixture and thermal constriction resistance. Pressure-sensitive film revealed that surface nonplanarity reduced the apparent contact area to 19.63 $mm^2$, approximately 15% of the nominal cross-sectional area of 126.7 $mm^2$. Further increases in pressure produced progressively smaller reductions in thermal contact resistance. Five measurements at each pressure, with disassembly and reassembly between tests, revealed a relative variation of approximately 22%. This finding highlights the importance of assessing the reproducibility of demountable thermal joints.

Although sapphire combines high bulk thermal conductivity with electrical insulation, interfacial resistance may severely limit heat transfer at millikelvin temperatures. Eisel et al. investigated copper–sapphire–copper assemblies incorporating indium foils at 30–100 mK [37]. The lowest thermal resistance was obtained with polished sapphire (roughness of 2.6 nm) additionally coated on each surface with a 3 µm layer of vapour-deposited indium. With indium driven into the normal state by a magnetic field of 32 mT, a heat load of approximately 5 µW raised the heated copper plate to about 128 mK, while the opposite plate and the helium mixture remained at approximately 56 and 50 mK, respectively (Fig. 2 of Ref. [37]). Simultaneous thermometry at these three locations established that most of the temperature drop occurred across the copper–sapphire–copper assembly. With the magnetic field switched off, the transition of indium into the superconducting state increased the thermal resistance of the assembly by approximately 50%.

Salerno, Kittel and Spivak investigated indium foil and Apiezon N grease as intermediate layers in brass, aluminium, copper and stainless-steel contacts at 1.6–6.0 K and clamping forces of 22–670 N [38]. At 6 K and 670 N, the thermal conductance of copper contacts increased from approximately 15–20 mW/K to 176 and 276 mW/K with indium foil and Apiezon N, respectively. For stainless steel, the corresponding values were approximately 1.1, 2.9 and 3.2 mW/K. Both intermediate layers reduced the dependence of conductance on clamping force, presumably through improved surface conformity and reduced constriction resistance. Apiezon N becomes rigid at cryogenic temperatures. The authors found that insufficient compression at room temperature could leave a thick grease layer that partially separated from the contacting surfaces during cooldown, increasing the thermal resistance. Sufficient preload during assembly is therefore essential.

For clean normal-metal contacts dominated by elastic electron scattering, the Wiedemann–Franz law provides an estimate of the differential electronic thermal conductance for small temperature differences, $G_\mathrm{e} \approx L_0T/R_\mathrm{e}$, where $R_\mathrm{e}$ is the electrical resistance across the joint and $L_0 = 2.44 \times 10^{-8}$ $\mathrm{W \cdot \Omega \cdot K^{-2}}$. For a finite temperature difference, assuming a temperature-independent electrical resistance and a constant Lorenz number, the electronic heat flow rate is given by

$$\dot{Q}_e = \frac{L_0}{2R_e}(T_{\mathrm{hot}}^2 - T_{\mathrm{cold}}^2), \tag{2}$$

where $T_{\mathrm{hot}}$ and $T_{\mathrm{cold}}$ are the temperatures at the hot and cold sides of the joint, respectively. Gold-plated copper contacts can exhibit electrical resistances below 10 nΩ [3]. However, electrical measurements alone cannot establish the contributions of phonon-mediated heat transfer, superconducting interlayers or electrically insulating substrates. Direct thermal characterisation at the intended operating temperature is therefore particularly valuable for such assemblies and for demountable joints [35–37].

## Thermal characterisation of mounted devices

The experimentally determined thermal resistance depends on the locations of heat deposition and temperature measurement (Fig. 1). Heating the cold plate characterises the refrigeration stage under load, whereas heating the specimen holder probes its thermal coupling to the plate. Heating the specimen itself and measuring its local temperature additionally probes heat transfer through the mounting interfaces and substrate. In the presence of parallel heat-flow paths through electrical leads or mechanical supports, the measured conductance characterises the entire assembly rather than an individual interface [36,39].

D’Andrea et al. investigated the thermalisation of a 2 × 2 mm silicon SQUID chip bonded to a printed circuit board using GE 7031 varnish, Apiezon N grease and rubber cement [39]. The dissipated power was varied through the SQUID bias, while the local electronic temperature was inferred from the Johnson noise of an embedded 0.5 mΩ resistor [Fig. 3(a)]. A second, independently mounted chip was bonded directly to the copper plate serving as the thermal bath. Its embedded resistor was connected to the input coil of the biased SQUID, allowing the thermometry to be tested without direct power dissipation in the control chip. The control chip remained close to the bath temperature, particularly at low bias powers. By comparison, at a bath temperature of 20 mK, approximately 3 nW dissipated in the rubber-cement-mounted SQUID raised its inferred temperature to about 93 mK [Fig. 3(b)].

The measured power–temperature characteristics were described by $P = k(T_s^n - T_{bath}^n)$, where $T_{\mathrm{s}}$ and $T_{\mathrm{bath}}$ are the specimen and bath temperatures, respectively, and $k$ and $n$ are empirical fitting parameters. The corresponding differential thermal conductance is $G(T) = nkT^{n-1}$. The fitted exponents ranged from 3.95 to 4.30, consistent with a substantial contribution from thermal boundary resistance. The exponent alone cannot identify which interface limits heat flow in the mounted chip. As shown in Table 2, the conductance of the GE 7031 mount decreased significantly after thermal cycling, whereas Apiezon N and rubber cement exhibited higher conductances without significant degradation. However, two successive cooldowns do not establish the reproducibility of independently prepared adhesive bonds.

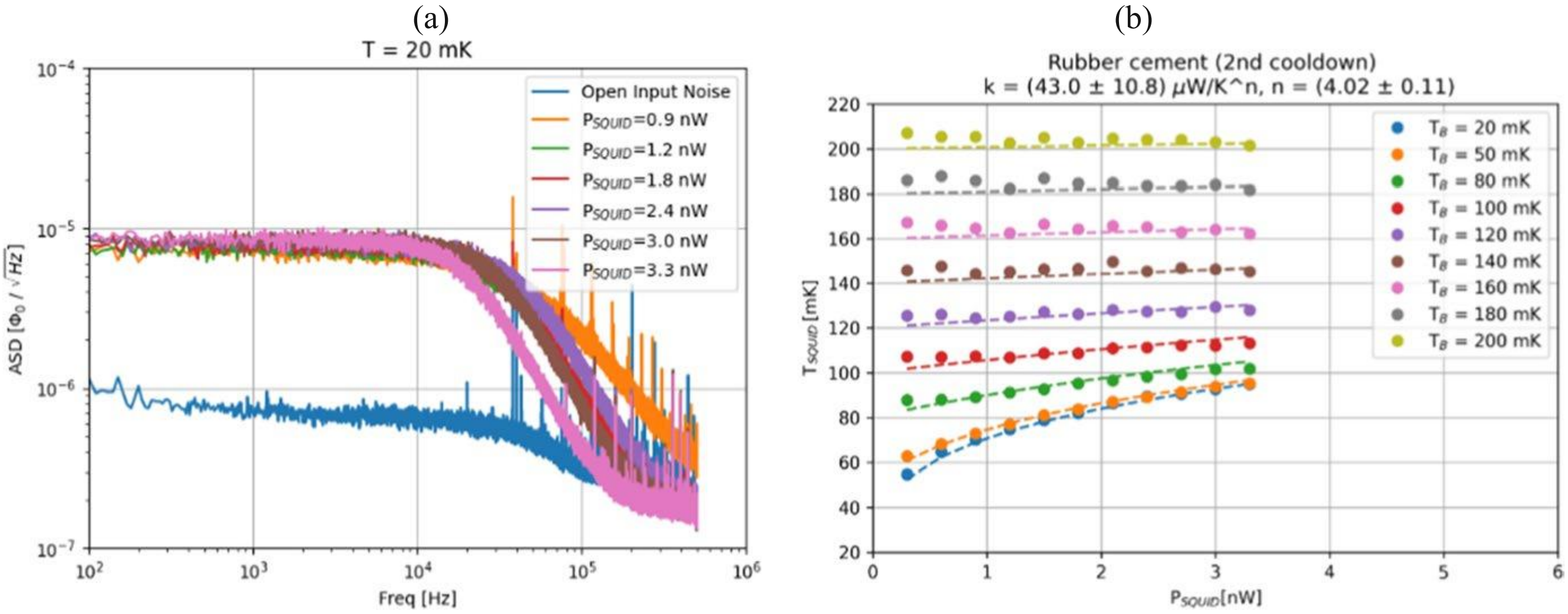

**Fig. 3.** (a) SQUID flux-noise spectra measured at a bath temperature of 20 mK for different dissipated powers. (b) Chip temperature inferred from Johnson noise as a function of dissipated power at several bath temperatures for the rubber-cement mount during the second cooldown. Reproduced from D’Andrea et al. [39], Fig. 5, with panel labels added, under the Creative Commons Attribution 4.0 International licence CC BY 4.0.

**Table 2. Differential thermal conductance (nW/K) of the mounted SQUID chip at 50 and 100 mK.**

| **Mounting medium** | **50 mK** | | **100 mK** | |
| --- | --- | --- | --- | --- |
| | **First cooldown** | **Second cooldown** | **First cooldown** | **Second cooldown** |
| GE 7031 varnish | 2.2 ± 0.3 | 1.1 ± 0.1 | 22 ± 2 | 9 ± 1 |
| Apiezon N grease | 17 ± 2 | 16 ± 2 | 133 ± 15 | 133 ± 15 |
| Rubber cement | 18 ± 2 | 20 ± 2 | 143 ± 16 | 165 ± 18 |

All conductances are given in nW/K. Values and reported uncertainties are taken from Table 1 of D’Andrea et al. [39]. The silicon chip dimensions were 2 × 2 × 0.675 mm, and the manually applied bonding layer was approximately 50 µm thick.

Bulk thermal conductivity measurements provide complementary information. Zhang et al. measured the thermal conductivities of EC1017 and Stycast 2850FT between 2.6 and 21 K, obtaining values of 0.06–0.70 and 0.04–0.51 W/(m·K), respectively, with a plateau-like temperature dependence above approximately 13 K [40]. For a uniform adhesive layer of thickness $t$ and area $A$, steady one-dimensional conduction between the two faces gives the heat flow

$$\dot{Q} = \frac{A}{t} \int_{T_{\text{cold}}}^{T_{\text{hot}}} \kappa(T) \, \mathrm{d}T. \tag{3}$$

For small temperature differences, the effective thermal conductance between the chip and its holder can be represented by a simple thermal network, $G_{eff} = \left[ R_1 + \frac{t}{A\kappa(T)} + R_2 \right]^{-1} + G_{||}$ where $R_1$ and $R_2$ are the differential thermal resistances of the chip–adhesive and adhesive–holder interfaces, respectively, and $G_{\parallel}$ represents additional parallel thermal paths connecting the same thermal nodes. Reducing the adhesive thickness provides progressively less benefit as the interfacial resistances become dominant. Conversely, a substantial parallel conductance may mask a poor adhesive bond.

Power-dependent local thermometry provides a quantitative basis for assessing the permissible dissipation within a mounted device. For small temperature differences at a fixed bath temperature, the additional permissible power is approximately $\delta P = G(T)\delta T$. For example, allowing an additional temperature rise of 1 mK at 100 mK, the conductances reported by D’Andrea et al. [39] after the second cooldown correspond to permissible powers of approximately 9, 133 and 165 pW for the GE 7031, Apiezon N and rubber-cement mounts, respectively. At 50 mK, the same allowable temperature rise of 1 mK corresponds to additional dissipated powers of only 1.1, 16 and 20 pW, respectively, illustrating how rapidly the permissible measurement power decreases with temperature. These estimates characterise the particular experimental assemblies rather than intrinsic properties of the bonding materials. Variations in bond geometry, preparation and thermal cycling limit the transferability of such results to other installations.

The measurements summarised in Table 3 characterise different aspects of thermal coupling: absolute joint conductance, improvement relative to untreated contacts, and effective conductance between a mounted device and its thermal reservoir. Their interpretation requires explicit identification of the thermal endpoints, contact geometry and experimental boundary conditions.

**Table 3. Thermal measurements on joints and mounted devices**

| Test article | Published quantity and conditions | Use in a thermal budget |
| --- | --- | --- |
| Bolted Cu–Cu joints [35] | At 1 K, the fitted conductances were 116 and 37 mW/K per screw for gold-plated and citric-acid-passivated joints, respectively, at an estimated preload of 3 kN per screw. | Joint fit from this test series. Record the number of bolts and the preload. |
| Pressed, gold-plated copper [36] | 8–20 K. About 22% relative variation of contact resistance on reassembly at fixed pressure. | Include remounting in the acceptance test. The reported spread belongs to this fixture. |
| Indium foil or Apiezon N in a pressed joint [38] | At 6 K and 670 N, thermal conductances for bare contacts, indium foil and Apiezon N were approximately 15–20, 176 and 276 mW/K for copper, and 1.1, 2.9 and 3.2 mW/K for stainless steel, respectively. | Estimation of joint thermal resistance and the benefit of intermediate layers for comparable contact geometry and clamping force. |
| Indium-coated sapphire–copper [37] | At a helium temperature of 50 mK and a heat load of approximately 5 µW, the heated and cold plates reached approximately 128 and 56 mK, respectively, with indium in the normal state. | Suitable where electrical insulation is required. Specify surface finish and deposition method. |
| Bonded silicon chip [39] | Two cooldowns at 100 mK gave 22 and 9 nW/K for GE 7031, and 133 nW/K for Apiezon N after both cooldowns (Table 2). | Differential conductance from chip to bath. Parallel paths and both interfaces contribute. |

## 5. Heat and electrical noise carried by the leads

Electrical connections provide an additional heat-transfer path between the specimen and its thermal environment (Fig. 1). At sufficiently low temperatures, as electron–phonon coupling weakens, electronic heat conduction through low-resistance contacts to well-thermalised metallic reservoirs can become the dominant cooling mechanism. Conversely, inadequately thermalised leads can introduce parasitic heat from warmer parts of the cryostat. Measurement lines may also transmit electromagnetic noise and thermal radiation to the specimen. Efficient electron cooling therefore requires both thermal anchoring of the conductors and suppression of unwanted electromagnetic energy over the relevant frequency range [4,5,41]. For a multicomponent cable of length l connecting two thermal reservoirs, the steady-state conductive heat flow in the absence of internal heat generation can be estimated by summing the contributions of its constituent materials,

$$\dot{Q} = \frac{1}{l} \sum_i A_i \int_{T_{cold}}^{T_{hot}} \kappa_i(T)\, dT. \tag{4}$$

Here, $A_i$ and $\kappa_i(T)$ are the cross-sectional area and thermal conductivity of the ith component, respectively. For a coaxial cable, the sum includes the centre conductor, dielectric and outer conductor [9]. Eq. (4) assumes that all components are thermalised at both ends of the cable segment. In practice, this condition may be difficult to achieve, particularly at intermediate thermal anchors. Mechanical clamping of the cable to a copper plate, as illustrated in Fig. 4(c, d), can provide effective thermal contact to the outer conductor. Thermalisation of the centre conductor is more difficult because of the intervening dielectric layer. Thermally anchored attenuators and dissipative filters can contribute to both conductor thermalisation and suppression of electromagnetic noise. However, their attenuation, operating temperature and distribution among the refrigeration stages must be selected with regard to the required signal bandwidth and available cooling power [9,41].

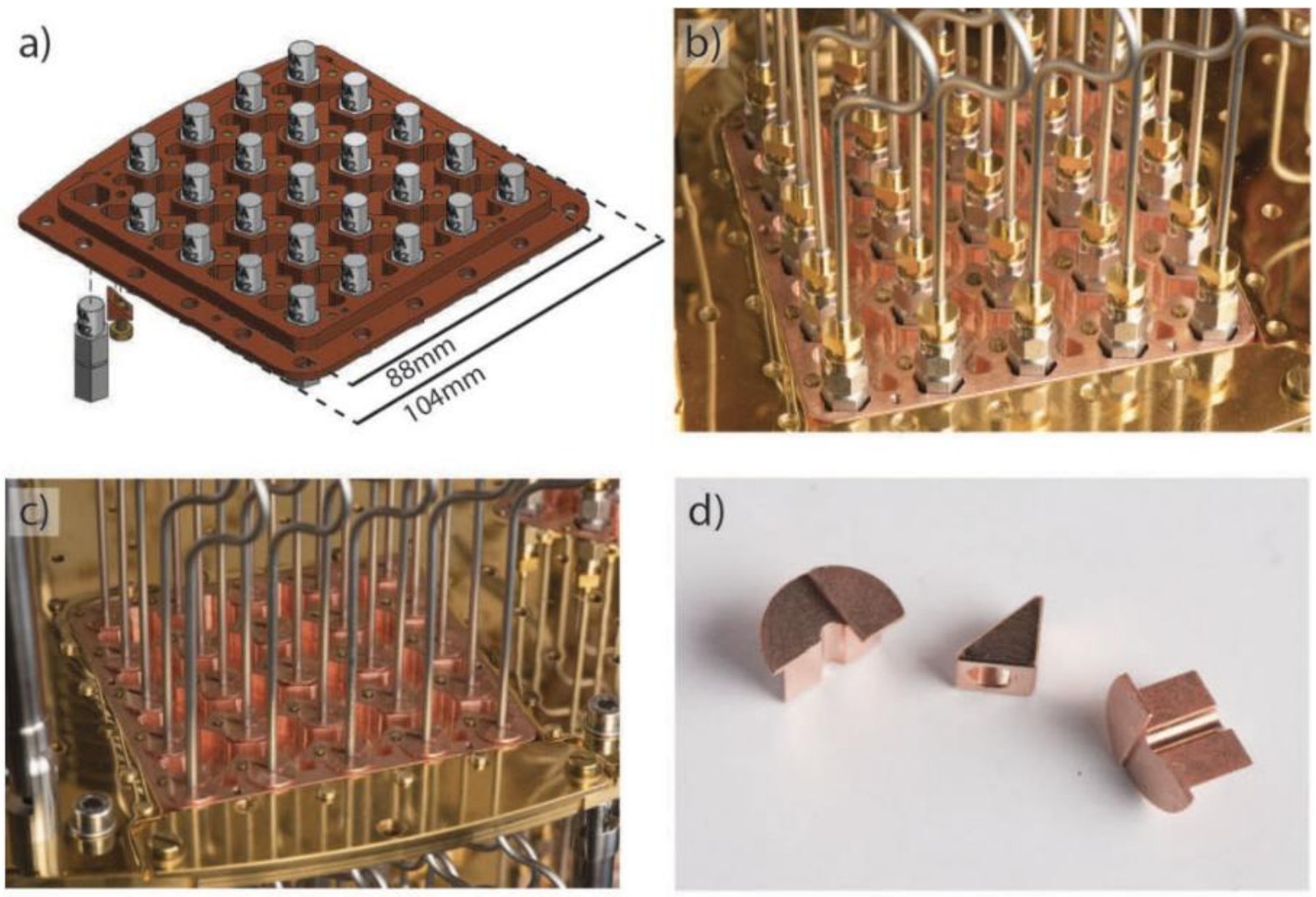

**Fig. 4.** Copper plates for mounting attenuators (a, b) and clamping cable adapters (c). The split adapter and wedge (d) provide thermal contact to the plate. Reproduced from Krinner et al. [9], Fig. 4(a–d), cropped to these four panels, under CC BY 4.0.

The passive heat load introduced by measurement wiring and the additional active load associated with signal dissipation can be determined separately. Krinner et al. evaluated passive loads by comparing the temperatures of the refrigeration stages before and after installation of the wiring harness, using previously measured cooling-power characteristics [9]. Before evaluating the additional heat loads on the cold plate and mixing chamber, the authors adjusted the still heater power to restore the original $^3He$ circulation rate of 0.69 mmol/s. This precaution prevented changes in refrigeration performance from being mistaken for additional conductive heat loads. With the wiring configuration unchanged, additional loads were determined by applying signals of known power. However, measurements at the refrigeration stage do not directly establish the power absorbed by the specimen, which requires additional information on signal transmission and absorption or independent local thermometry.

The results of Krinner et al. illustrate the importance of intermediate thermal anchoring (Table 4). For nominally identical stainless-steel coaxial cables, the passive heat loads on the mixing chamber were $13 \pm 6$ nW per drive line and $29 \pm 5$ nW per flux-bias line [9]. The authors attributed the difference to the absence of an attenuator at the intermediate cold plate in the flux-bias lines, allowing additional heat transfer through the centre conductor and dielectric. The active heat load associated with current-carrying leads can be investigated independently of the specimen. Krinner et al. [9] short-circuited a flux-bias line at the mixing chamber and measured the heat loads produced by different DC currents. The additional loads followed a quadratic current dependence, with effective resistances of $0.15 \pm 0.01\ \Omega$ and $0.42 \pm 0.02\ \Omega$ for the mixing chamber and the intermediate cold plate, respectively. At a current of 1 mA through the cold section of the line, the corresponding additional load on the mixing chamber was approximately 150 nW, more than five times the passive load of the same type of line. Such a measurement provides a useful means of assessing wiring-induced heating before installing the specimen.

Colin investigated the thermalisation of a ribbon cable comprising 50 insulated manganin wires of 0.1 mm diameter in a pumped $^4He$ cryostat operating near 1.4 K [42]. The ribbon cable was placed in a 0.1 mm deep slot machined into a copper clamp. The slot depth matched the wire diameter, so that no mechanical pressure was exerted on the wires. An electrically insulating epoxy (Epo-Tek 353ND-4) filled the gaps and provided distributed thermal contact. Temperatures were measured upstream and downstream of the thermal anchor and at the anchor itself. With an applied heating power of 20 µW, the temperature upstream of the anchor reached approximately 2.2 K, whereas the downstream temperature remained near 1.35 K, close to the anchor temperature of 1.34 K. These results illustrate the effectiveness of distributed thermal contact between insulated measurement wires and a metallic heat sink.

**Table 4. Passive loads at the mixing chamber for installed radio-frequency (RF) and direct-current (DC) wiring.**

| Line or harness | Mixing-chamber load | Configuration and interpretation |
| --- | --- | --- |
| RF drive line [9] | $13 \pm 6$ nW per line | Stainless-steel coaxial cable with 20 dB attenuators at the 4 K stage, intermediate cold plate and mixing chamber. |
| Flux-bias line [9] | $29 \pm 5$ nW per line | Same nominal coaxial cable, with a 10 dB attenuator at the 4 K stage and no attenuator at the intermediate cold plate. |
| Output line [9] | $20 \pm 16$ nW per line | Niobium–titanium coax below 4 K. The uncertainty limits comparisons with the drive line. |

| Line or harness | Mixing-chamber load | Configuration and interpretation |
| --- | --- | --- |
| Complete RF harness [9] | 1.4 ± 0.2 μW in total | Installation of the RF wiring increased the mixing-chamber temperature from 6.1 ± 0.1 to 8.4 ± 0.2 mK with the signal sources switched off. |
| DC wiring harness [43] | ≤ 0.8 μW, in total, at approximately 11 mK (estimated) | 32 individually shielded twisted pairs. Brass wires above 4 K and CuNi-coated NbTi wires below 4 K, both 0.1 mm in diameter. CuNi braided shields thermally anchored at each refrigeration stage. |

Broadband suppression of electromagnetic noise generally requires a combination of filters operating through different physical mechanisms. Thalmann et al. compared RC, capillary, metal-powder and ferrite-compound filters [44]. In 1 m long capillary filters filled with conductive silver epoxy, the transmitted signal reached the instrumental noise floor at approximately 900 and 570 MHz for copper and manganin wires, respectively. Metal-powder filters exhibited reduced attenuation above approximately 7–10 GHz owing to parasitic coupling between coil windings. A ferrite-compound filter based on a structured transmission line exhibited a cutoff frequency of approximately 200 MHz, attenuation exceeding 60 dB above 3 GHz and transmission below the instrumental noise floor at 5 GHz. The transmission characteristics of the capillary and ferrite-compound filters were measured at 77 and 300 K.

The combination of RC, capillary and ferrite-compound filters provided broadband noise suppression while retaining the required measurement bandwidth. However, magnetic saturation of the ferrite in a sufficiently strong external field reduces magnetic losses and shifts the cutoff frequency upwards, necessitating complementary field-insensitive filtering. The high capacitance of capillary filters may also limit the time resolution of transport measurements.

Using this filtering scheme, the authors resolved multiple Andreev reflections up to sixth order in superconducting aluminium single-atom contacts at a bath temperature of approximately 25 mK. Although the resulting spectra could be fitted using a zero-temperature model, the measurements did not permit an independent determination of the electron temperature [44].

A direct assessment of the influence of filtering on electron temperature was performed by Scheller et al. [41]. Using a GaAs quantum dot as an electron thermometer, the authors measured an electron temperature of 18 ± 3 mK with silver-epoxy microwave filters installed. Replacing the filters with plain adapters increased the electron temperature to approximately 75 mK. Following further modifications, including an additional filtering stage and an improved sample holder, an electron temperature of 7.5 ± 0.2 mK was achieved in a metallic Coulomb blockade thermometer at a mixing-chamber temperature of approximately 5 mK. The authors explicitly noted that the individual contributions of the additional filtering stage and the improved sample mounting could not be separated.

These experiments illustrate the distinction between the attenuation of electrical disturbances, the heat load imposed on the refrigeration stage and the electron temperature achieved in the specimen. Each quantity requires an appropriate independent measurement. In particular, controlled modifications of the filtering circuit, accompanied by local electron thermometry, can establish whether electromagnetic interference limits specimen cooling.

## 6. Specimen temperature and local thermometry

At sufficiently low temperatures, the electronic and phonon subsystems of a specimen may remain out of thermal equilibrium even under stationary experimental conditions. The electrical power associated with the voltage drop across the measured region is $P_{el} = \langle I(t)V(t) \rangle$, which reduces to $I_{rms}{}^2R$ for an Ohmic specimen with constant resistance. However, particularly in mesoscopic conductors, energy relaxation may occur outside the region in which the voltage drop is measured. Thermal analysis therefore requires knowledge of the power actually deposited in the electronic subsystem under investigation. When electron–electron scattering establishes internal equilibrium within the electronic subsystem, the electrons can be characterised by a local electron temperature $T_{\mathrm{e}}$. In normal metals in the regime of the conventional fifth-power law, the net power transferred from electrons to phonons is given by [45]

$$P_{e-ph} = \Sigma\Omega\left(T_e^5 - T_{ph}^5\right), \tag{5}$$

where $\Sigma$ is the electron–phonon coupling constant, $\Omega$ is the metal volume participating in heat exchange, and $T_{ph}$ is the local phonon temperature. For small temperature differences, the corresponding thermal conductance is $G_{e-ph} = 5\Sigma\Omega T^4$. Wellstood, Urbina and Clarke investigated electron overheating in thin Au–Cu alloy films using SQUID-based Johnson–Nyquist noise thermometry and superconducting Nb electrodes to suppress electronic heat conduction into the leads [45]. Their measurements yielded $\Sigma = (2.4 \pm 0.6) \times 10^9$ W $m^{-3}$ $K^{-5}$ and a temperature exponent of $4.87 \pm 0.05$, consistent with the electron–phonon cooling model rather than a model dominated by Kapitza resistance. At a bath temperature of 25 mK, measurable electron overheating occurred at dissipated powers of approximately $10^{-15}$ W. For illustration, assuming uniform electron heating and electron–phonon coupling as the only cooling mechanism, Eq. (5) predicts electron temperatures of approximately 53, 35 and 27 mK for metal volumes of 1, 10 and 100 $\mu m^3$, respectively, at a phonon temperature of 25 mK and a dissipated power of 1 fW, using the above value of $\Sigma$.

The addition of a metallic cooling fin increased the volume available for electron–phonon energy transfer, increasing the power required to produce measurable overheating by almost five orders of magnitude. Applying this approach to SQUID shunt resistors reduced their effective electron temperature from approximately 150 to 50 mK and improved the noise energy sensitivity by a factor of about three [45]. However, under nonuniform heating, the effective cooling volume is limited by the distance over which electrons diffuse before transferring energy to phonons. Moreover, neither the coupling constant nor the temperature exponent established for Au–Cu alloy films should be assumed to apply universally to disordered semiconductors, insulating materials or superconductors.

The cooling fins investigated by Wellstood et al. [45] and the adhesive bonds studied by D’Andrea et al. [39] illustrate two distinct approaches to specimen thermalisation: increasing the volume available for electron–phonon energy transfer and improving the thermal connection of the mounted device to the bath. Distinguishing these mechanisms experimentally requires independent information on the electronic and phonon temperatures, since local electron thermometry alone cannot unambiguously identify the dominant thermal bottleneck.

Resistance thermometry at millikelvin temperatures is subject to both self-heating of the sensing element and the influence of external magnetic fields on its resistance. Watanabe et al. investigated two commercial $RuO_2$-based thick-film resistors (Scientific Instruments RO-600A) over the temperature range of 50–300 mK in magnetic fields up to 8 T, using a $^3He$ melting-curve thermometer as an independent temperature reference [46]. The reference thermometer was located in a region where the applied magnetic field was compensated, while both the reference thermometer and the resistors under investigation were thermally connected to the mixing chamber through high-conductivity metallic links. At 50 mK, the magnetoresistance was approximately −1.8% to −1.7% at 0.5 T, whereas at 80 mK it reached +8.2 to +8.7% at 8 T. Since these resistors have a negative temperature coefficient of resistance, the negative magnetoresistance at low fields produces apparent heating, whereas the positive magnetoresistance at higher fields produces apparent cooling when a zero-field calibration is used. A field-dependent calibration $R(T, B)$ is therefore required for accurate thermometry under these conditions.

The authors also investigated self-heating of the resistors, describing heat transfer to the mixing chamber by an empirical power-law model with temperature exponents of approximately 3.4–3.5. Extrapolation of this model indicated that excitation powers below 0.2 pW at 30 mK and 5 fW at 10 mK would be required to limit relative overheating to 1%. Nevertheless, the resistance showed signs of saturation below 15 mK, which the authors attributed to a possible residual heat input of approximately 0.1 pW. The dominant thermal bottleneck could not be uniquely identified [46]. These results demonstrate the importance of independently assessing thermometer self-heating, parasitic heat inputs and magnetic-field-dependent calibration when interpreting low-temperature transport measurements.

The temperature indicated by a resistance thermometer depends on its thermal coupling to both the object under investigation and the surrounding environment. Dhuley and Van Sciver encapsulated eight Cernox 1050-SD thermometers in Stycast 2850FT epoxy to reduce thermal coupling to liquid helium, leaving the mounting face free of epoxy for direct contact with the measured surface [47]. The resulting calibration shifts did not exceed 25 mK at 4.2 K and 0.4 K at 77 K. However, calibration stability alone does not establish measurement accuracy under thermal load, which also depends on competing heat-transfer paths, sensor self-heating and thermal response time.

A temperature-dependent physical property of the specimen itself may serve as a thermometric observable, provided that its dependence on temperature is independently established under equilibrium conditions. For an equilibrium resistance calibration $R_0(T, B)$, established at sufficiently low excitation, the temperature resolution at fixed magnetic field is approximately $\delta T \approx \delta R / |(\partial R_0/\partial T)_B|$, where $\delta R$ is the resistance resolution. This approach requires a monotonic and sufficiently sensitive calibration. The temperature resolution should be distinguished from the overall uncertainty of the inferred temperature. The latter may also include contributions from magnetic-field uncertainty, calibration uncertainty, instrumental drift and other systematic effects. A practical test for electron overheating consists in progressively reducing the excitation current while monitoring the specimen resistance at constant bath temperature and magnetic field. Provided that intrinsic nonlinear transport effects are negligible, the absence of a measurable resistance change places an upper bound on the corresponding change in electron temperature, determined by the temperature resolution of the measurement. However, current-independent parasitic heat inputs may maintain the electrons above the bath temperature even in the limit of vanishing excitation current.

A further difficulty arises when the resistance approaches a temperature-independent plateau. As $(\partial R_0/\partial T)_B$ approaches zero, the resistance progressively loses its usefulness as a thermometer. Under these conditions, distinguishing intrinsic resistance saturation from incomplete electron thermalisation requires an independent temperature-sensitive observable.

Coulomb blockade thermometry is based on the temperature-dependent suppression of conductance near zero bias in an array of metallic islands connected by tunnel junctions. This suppression arises from the competition between electrostatic charging energy and thermal excitations, allowing the electron temperature of the islands to be determined from the conductance characteristic. Bradley et al. enhanced electron–phonon heat transfer by increasing the metallic island volume through electroplated gold thermalisation blocks, while incorporating on-chip RC filters to suppress electromagnetic disturbances [48]. Immersion of a second device in the $^3He$–$^4He$ mixture, combined with thermal anchoring of its electrical leads through sintered silver heat exchangers, substantially accelerated thermal equilibration compared with operation in vacuum.

At a mixing-chamber temperature of approximately 2.7 mK, the electron temperature inferred from the conductance of the immersed thermometer remained approximately 3.8 mK. Following Joule heating, the electron temperature relaxed exponentially towards its stationary value with a time constant of 570 s [48]. For an exponential relaxation with this time constant, approximately 29 min would be required for the initial temperature excursion to decrease to 5% of its original value. Joule heating associated with the conductance measurement was estimated to be approximately 1 aW per island, whereas fitting the experimental data to a thermal model suggested a parasitic heat input of at least 300 aW per island [48]. However, the parasitic heat input and the electron–phonon coupling parameter $\Sigma\Omega$ could not be determined independently with sufficient accuracy. Both parasitic heating of the metallic islands and excess voltage noise across the tunnel junctions were considered possible causes of the observed low-temperature saturation. Thus, even when the thermometer directly probes the electronic subsystem, distinguishing actual electron overheating from disturbances affecting the thermometric signal remains essential.

Quantum dot thermometry exploits the thermal broadening of the Fermi–Dirac distribution in electron reservoirs coupled to a discrete energy level. Maradan et al. investigated gate-defined quantum dots in a GaAs two-dimensional electron gas using both direct transport and charge sensing [49]. Both methods yielded electron temperatures close to 10 mK, with no further reduction observed upon cooling the nuclear demagnetisation stages integrated into the measurement leads below 1 mK. In direct transport measurements, the electron reservoir connected to the current preamplifier appeared slightly warmer. Interchanging the preamplifier connections reversed the observed temperature asymmetry.

Charge sensing allows reservoir thermometry without a net current flowing through the quantum dot under investigation, although the charge sensor itself still dissipates power. The sensitivity of this method to electrostatic instabilities was demonstrated during repeated measurements of the same charge transition. A local charge rearrangement reversed the sign of the sensor response and increased the apparent electron temperature from 18 to 52 mK (Fig. 4(d) of Ref. [49]). This observation illustrates the importance of checking the reproducibility of individual transition curves and the stability of the sensor configuration before attributing changes in the inferred temperature to electron heating.

Shubnikov–de Haas (SdH) oscillations provide another means of determining the electron temperature through the thermal broadening of the Fermi–Dirac distribution. Munasinghe et al. investigated current-induced electron heating in high-mobility GaAs/AlGaAs two-dimensional electron systems at bath temperatures of 1.6–4.2 K and AC excitation currents up to 12 μA [50]. After subtracting the slowly varying magnetoresistance background, the authors fitted the SdH oscillations using a simplified expression based on the Lifshitz–Kosevich theory. The inferred electron temperature increased approximately linearly with excitation current at a rate of $(4.93 \pm 0.04)$ mK/μA under the experimental conditions studied.

A practical consistency check consists in comparing the magnetic-field dependence of the oscillation amplitudes measured at increased excitation current with that obtained at low excitation and elevated bath temperatures. Agreement over several successive oscillations supports a thermal interpretation.

However, changes in the quantum lifetime of charge carriers may also modify the oscillation amplitude through the Dingle damping factor and should be considered when inferring electron temperatures.

Pothier et al. used superconducting tunnel probes to measure local electron energy distributions in voltage-biased copper wires at a bath temperature of 25 mK [51]. At the centre of a 1.5 µm wire, the distribution exhibited two steps reflecting the Fermi distributions of the two reservoirs. In one of the 5 µm wires, a Fermi–Dirac function adequately described the distribution at the centre, whereas a distinct kink persisted 1.1 µm from one reservoir. Thus, even within the same conductor, the applicability of a local electron temperature may depend on position.

The interpretation of a temperature reading therefore requires identification of the subsystem being probed and verification of the conditions under which the thermometric observable can be related to temperature. Table 5 summarises the physical principles and limitations of the thermometric methods discussed above.

**Table 5. Physical principles and limitations of low-temperature thermometry**

| Thermometric method | Measured observable and physical quantity inferred | Main limitations |
| --- | --- | --- |
| Mounted resistance thermometer [46,47] | Temperature-dependent resistance of the sensing element, thermally coupled to the object under investigation. | Sensor self-heating, magnetoresistance, imperfect thermal coupling and finite response time. |
| Johnson–Nyquist noise thermometry [39,45] | Thermal electrical noise reflecting the electron temperature of a resistive element. | Amplifier noise, gain and bandwidth calibration, excess nonthermal noise. |
| Coulomb blockade thermometry (CBT) [48] | The conductance dip near zero bias reflects the electron temperature of the metallic islands. | Joule heating, parasitic heat input and voltage-noise-induced broadening. |
| Quantum dot thermometry [49] | The width of a current step or charge transition reflects the electron temperature of the reservoir. | Lifetime broadening, charge instabilities, electrical noise and measurement-induced heating. |
| Shubnikov–de Haas thermometry [50] | Thermal damping of quantum oscillations in magnetoresistance, reflecting the carrier temperature. | Uncertainty in the effective mass, variations in the quantum lifetime and nonthermal carrier distributions. |
| Tunnel spectroscopy [51] | The differential conductance of a tunnel junction provides access to the local electron energy distribution. | Energy resolution, probe density of states and measurement perturbation. A unique electron temperature requires local thermal equilibrium. |

## 7. Electronic transport under electrical bias and microwave irradiation

External heating of the specimen holder and electrical power dissipation within the specimen probe different parts of the thermal network (Fig. 1). While the former primarily characterises thermal coupling between the holder and the cold stage, the latter also involves energy relaxation within the specimen and heat removal through its electrical contacts. In transport experiments, however, changes in electrical resistance or conductance under external excitation do not necessarily originate from heating. An applied electric field or microwave irradiation may directly modify electron transport, phase coherence or the electronic energy distribution. Thermal and nonthermal contributions may also coexist. The following examples illustrate how equilibrium temperature dependences, independent electron thermometry and analysis of the transport regime can help distinguish these contributions.

### Electron heating and microwave-induced dephasing in bismuth and silver

Quantum interference corrections to the conductivity of disordered conductors are sensitive to the phase coherence of electrons. While a magnetic field modifies the relative phase of interfering electron trajectories, increasing the electron temperature generally enhances inelastic scattering and reduces the phase-coherence time. An alternating electric field may additionally induce dephasing without appreciable electron heating. Quantum corrections to magnetoconductivity can therefore serve either as a thermometric observable or as a probe of nonthermal processes.

Komnik et al. investigated electron overheating in disordered bismuth films approximately 10 nm thick over a temperature range of 0.3–10 K [52]. The electron temperature was inferred by comparing the phase-relaxation time determined from magnetoconductivity measurements under electrical bias with its equilibrium temperature dependence measured at low excitation. An energy-balance model was used to determine the electron–phonon energy-relaxation time. An essential condition for this analysis was efficient heat removal from the phonon subsystem, achieved through favourable acoustic coupling to a calcite substrate or direct contact with superfluid helium.

In the dirty limit ($q_{\mathrm{ph}} l \ll 1$), the electron–phonon energy-relaxation rate exhibited an approximately $T^4$ dependence, consistent with theoretical predictions of weakened electron–phonon interaction in disordered metals. Here, $q_{\mathrm{ph}}$ is the characteristic thermal-phonon wave number and $l$ is the electron mean free path. For the 9.2 nm thick Bi film on calcite, a measuring current of 1 µA produced no detectable electron overheating at 1 K but caused measurable overheating below 0.7 K.

Belevtsev et al. studied the influence of a high-frequency electric field (9.4 GHz) on quantum corrections to the conductivity of Bi films deposited on sapphire. During measurements at 1.1–4.2 K, both the specimen and the microwave resonator were immersed in liquid helium [53]. Owing to strong spin–orbit interaction, microwave-induced suppression of weak antilocalisation increased the film resistance, whereas equilibrium heating produced the opposite effect. This difference is possible because the equilibrium temperature dependence of conductivity includes both quantum interference and electron–electron interaction corrections, while the microwave response under the conditions studied was dominated by the interference contribution. The authors estimated an irradiation-induced temperature rise not exceeding approximately 0.1 K. The temperature dependence of the microwave-induced conductivity correction was consistent with theoretical predictions based on phase-relaxation parameters obtained independently from magnetoconductivity measurements. Although the resistance change was proportional to the incident microwave power, such linearity alone cannot distinguish thermal and nonthermal mechanisms, since weak heating may produce a similar power dependence. The opposite signs of the resistance changes under microwave irradiation and equilibrium heating provide more compelling evidence for a direct influence of the alternating electric field on electron phase coherence.

Wei, Pereverzev and Gershenson separated microwave-induced dephasing from electron overheating in quasi-one-dimensional silver wires equipped with metallic cooling fins [54]. The fins enhanced heat removal through electronic diffusion, while their spacing, exceeding the electron phase-coherence length, preserved the one-dimensional character of the quantum interference corrections. The phase-coherence time was determined from the low-field magnetoresistance, whereas the temperature-dependent electron–electron interaction correction to resistance at higher magnetic fields provided an independent thermometric observable within the same specimen. At a bath temperature of 0.2 K, microwave irradiation substantially reduced the phase-coherence time without detectable electron overheating over a wide range of microwave powers. Increasing the attenuation of the microwave line also weakened the low-temperature saturation of the phase-coherence time, suggesting that even sub-picowatt levels of parasitic microwave noise may obscure the intrinsic temperature dependence of electron dephasing.

Taken together, the studies of Bi films and Ag wires demonstrate that changes in quantum interference under electrical bias or microwave irradiation cannot generally be interpreted in terms of electron heating alone. Comparison with equilibrium temperature dependences may reveal inconsistencies with a purely thermal interpretation. An independent thermometric observable within the same specimen, provided that it is not directly affected by the external excitation, allows an upper limit on undetected electron overheating to be established within the limits of its temperature sensitivity and measurement uncertainty [52–54].

### Local heating in a point-contact constriction

Metallic point contacts provide a particularly illustrative example of local overheating, since the temperature in the constriction may substantially exceed that of the surrounding specimen. Depending on the relationship between the contact diameter $d$, the elastic mean free path $l_{\mathrm{el}}$, and the inelastic mean free path $l_{\mathrm{in}}$, three characteristic transport regimes can be distinguished: ballistic, diffusive spectroscopic and thermal. In the ballistic regime ($d \ll l_{\mathrm{el}},\ l_{\mathrm{in}}$), electrons traverse the constriction with negligible scattering. In the diffusive spectroscopic regime ($l_{\mathrm{el}} \ll d \ll l_{\varepsilon}$), electrons undergo elastic scattering while retaining their excess energy, where $l_{\varepsilon} \sim \sqrt{l_{el} l_{in}}$ is the characteristic energy-relaxation length in the diffusive limit. In both spectroscopic regimes, electrons can acquire an excess energy of up to $e|V|$ before undergoing inelastic scattering, enabling energy-resolved measurements. When the contact diameter substantially exceeds the energy-relaxation length ($d \gg l_\varepsilon$), energy is dissipated locally, and the thermal regime may be established. For a symmetric metallic homocontact in the thermal limit, assuming predominantly electronic heat conduction obeying the Wiedemann–Franz law with a constant Lorenz number $L$, the temperature at the contact centre is given by [55]

$$T_{PC}^2 = T_{bath}^2 + \frac{V^2}{4L}, \tag{6}$$

where $V$ is the voltage across the contact. For the Sommerfeld value of the Lorenz number, $L_0 = 2.44 \times 10^{-8}$ $V^2/K^2$, and negligible bath temperature compared with the contact temperature, this relation yields approximately 3.2 K/mV. For example, at a bath temperature of 4.2 K, Eq. (6) predicts a contact temperature of approximately 16.5 K at a bias voltage of only 5 mV, assuming $L = L_0$.

Gamayunova et al. found that most point-contact spectra obtained on $KFe_2As_2$ were consistent with a thermal regime, in which the nonlinearity of the current–voltage characteristic reflects the temperature-dependent resistivity and the spatial distribution of temperature within the contact [56]. In contrast, selected contacts on the same compound exhibited a reproducible maximum in $d^2V/dI^2$ near 20 mV and considerably weaker variations of the differential resistance $dV/dI$ with bias, consistent with a spectroscopic regime [57]. These results illustrate the importance of establishing the transport regime of individual contacts before assigning a spectroscopic origin to the observed features.

Naidyuk et al. demonstrated that different transport regimes may occur within a single bias sweep in point contacts on $Ba_{0.75}Na_{0.25}Fe_2As_2$ [58]. At high bias, the differential resistance and its asymmetry were consistent with thermal effects governed by the temperature dependences of resistivity and thermopower. The inferred contact temperature increased at approximately 1.8 K/mV in the high-bias limit, corresponding to an effective Lorenz number of approximately $3L_0$. At lower bias, reproducible features potentially associated with Andreev reflection were observed, whereas the crossover to the thermal regime complicated the identification of additional superconducting gap features.

These investigations demonstrate that adequate cooling of the bulk specimen does not necessarily prevent local overheating in a current constriction. Comparison with temperature-dependent resistivity, analysis of bias asymmetry and reproducibility across independently formed contacts provide complementary means of distinguishing thermal and spectroscopic contributions. For $LaCuSb_2$ and $La(Cu_{0.8}Ag_{0.2})Sb_2$, the persistence of characteristic spectral features in both homocontacts and heterocontacts with Cu or Ag counterelectrodes indicated that the contribution of the counterelectrodes to the observed spectra was negligible [59].

# 8. Diagnostic framework and reporting of specimen temperature

The experimental studies considered above demonstrate that identifying the dominant thermal bottleneck requires controlled variations of the applied heat load and independent observations at different locations within the experimental assembly. Comparison of refrigeration-stage characteristics before and after installation of the measurement wiring allows parasitic heat loads to be evaluated. Heater measurements at the specimen holder and local thermometry under electrical bias provide complementary information on heat transfer from the specimen to the cold stage. Controlled modifications of electrical filtering and radiation shielding further assist in distinguishing thermal effects from direct electromagnetic perturbations. Table 6 summarises representative diagnostic approaches and the corresponding limitations of their interpretation.

For a thermal subsystem characterised by a single dominant heat capacity $C$ and an effective differential thermal conductance $G$ to a reservoir at fixed temperature, the linearised heat balance can be written as

$$C\frac{d(\delta T)}{dt} + G\delta T = \delta P(t). \tag{7}$$

A small step in dissipated power produces a stationary temperature rise $\delta T = \delta P/G$ and a characteristic relaxation time $\tau = C/G$. These quantities provide complementary measures of thermal coupling and equilibration. The increased cooldown time associated with thermal damping (Section 3) and the slow electron-temperature relaxation observed in nanoelectronic devices (Section 6) illustrate the practical importance of considering both thermal conductance and equilibration time. Real experimental assemblies generally contain multiple thermal subsystems and parallel heat-transfer paths (Fig. 1). Consequently, a single measured temperature or relaxation time does not necessarily characterise the entire specimen. Measurements at different locations and under controlled variations of heating power are therefore particularly informative.

## Measurement uncertainty and experimental reporting

The reliability of thermal characterisation depends on the uncertainty of both the applied heating power and the resulting temperature difference. When temperature changes become comparable to measurement uncertainty or instrumental drift, only limits on the thermal conductance may be established, provided that the relevant heat-flow paths are known. If a known additional power $\delta P$ is deposited at the node monitored by the thermometer, the reservoir is held at a fixed temperature, and no steady-state rise is resolved, the effective conductance in linear response satisfies

$$G \geq \frac{\delta P}{\delta T_{min}}, \tag{8}$$

where $\delta T_{\text{min}}$ is the upper limit on the undetected steady-state temperature rise, estimated from the measurement uncertainty and instrumental drift under the stated experimental conditions. This also establishes a corresponding upper bound on the effective thermal resistance. The bound includes all parallel paths to the reservoir. Attributing it to a particular joint requires an independent estimate of the heat carried by the other paths. Evaluation of measurement uncertainty should account for thermometer calibration, measurement resolution, temporal stability and, where relevant, correlations between measured quantities, following established metrological principles [60]. Variations associated with independent reassembly or thermal cycling should be distinguished from the uncertainty of individual measurements. To facilitate the interpretation and reproducibility of low-temperature experiments, the following information is particularly relevant:

***Thermometric observable and sensing location.*** Identification of the thermal subsystem being probed, the thermometric principle, calibration range, magnetic-field dependence and measurement uncertainty.

***Experimental configuration and thermal load.*** Specimen mounting, thermal anchoring of measurement leads, electromagnetic filtering and radiation shielding, together with the magnitude and location of applied or dissipated power.

***Thermal equilibration and stability.*** Equilibration time following changes in temperature, electrical bias or magnetic field, temperature stability during measurements and the available measurement time in cyclic refrigeration systems. Thermal stabilisation of the specimen does not necessarily imply equilibration of its internal degrees of freedom, as illustrated by slow spin relaxation in molecular magnets, where the apparent magnetic blocking temperature depends on the experimental timescale [61].

***Independent verification of thermalisation.*** The response to controlled variations of excitation power, thermal coupling or electromagnetic environment, supplemented where possible by independent local thermometry. The sensitivity of these tests determines the magnitude of temperature deviations that may remain undetected.

If no change is detected, the smallest resolvable change in the measured quantity should be reported for the sensing location and measurement bandwidth. Where a valid thermometric calibration is available, this limit should be expressed as a temperature difference.

The importance of independent verification is particularly evident in measurements of superconducting films. Tamir et al. eliminated apparent low-temperature resistance saturation in amorphous InO and few-layer $NbSe_2$ films by introducing additional low-pass filters [62]. In granular In–$InO_x$ composites, Zhang et al. observed persistent resistance saturation despite extensive electromagnetic filtering. At a magnetic field of 0.03 T, introducing a 2 GHz signal or bypassing a room-temperature low-pass filter reduced the resistivity by up to 25% [63]. These contrasting observations illustrate why sensitivity to electromagnetic disturbances alone cannot establish electron overheating.

**Table 6. Diagnostic procedures for identifying thermal and nonthermal effects in low-temperature measurements.**

| Observed symptom | Controlled comparison | Interpretation or follow-up |
| --- | --- | --- |
| Plate warms after wiring, with sources off. | Compare heater curves before and after wiring at the same $^3He$ circulation rate. Then switch the signal sources off and on. | The passive load of 66 RF lines was $1.4 \pm 0.2$ µW [9]. Source-on measurements assess additional signal dissipation. |
| Suspended holder warms under load. | Holder-heater sweep with simultaneous holder and plate thermometry. | The isolated platform supported 113 µW at 100 mK, about one seventh of the mixing-chamber value [30]. Stiffer thermal links may compromise vibration isolation. |
| Chip warms under bias while the plate is stable. | Compare electron, substrate and holder temperatures as functions of dissipated power, where accessible, before and after thermal cycling. | The GE 7031 chip-to-bath conductance fell from 22 to 9 nW/K at 100 mK between cooldowns [39]. If only electrons warm, test energy relaxation and heat diffusion through the leads [45]. |
| Slow temperature recovery after a power step. | Up/down heater steps with simultaneous holder and plate thermometry; readout time constant. | If a single thermal mode dominates and the readout is sufficiently fast, an exponential fit yields its relaxation time. Electron cooling after Joule heating yielded 570 s [48]. |
| Voltage-noise peak at the cryocooler frequency. | Synchronous measurement of holder motion, local temperature and voltage; variation of field or bias. | At ~1 Hz, cold-stage motion relative to the head was 24 µm (GM) and 14 µm (PT), peak-to-peak [25]. Field and bias dependences help distinguish pickup from thermal modulation. |
| Thermometer reading changes during a field sweep. | Fixed-field comparison with a field-calibrated reference, repeated at lower sensor excitation. | Field-dependent calibration helps separate magnetoresistance from temperature changes [46]; excitation dependence tests for sensor self-heating. |
| Resonator loss persists on cooling. | Variation of shielding at fixed wiring and readout power; separate filter comparison. | Infrared shielding increased $Q$ from about $10^5$ to $2 \times 10^6$ [31]. A shielding response indicates radiative coupling, not necessarily bulk heating. |
| Quantum interference effects weaken under microwave irradiation. | Comparison of responses to equilibrium warming and irradiation, with independent electron thermometry. | A sign reversal relative to equilibrium warming rules out uniform heating as the sole cause. Independent thermometry constrains residual heating [52–54]. |
| Broad feature in a point-contact spectrum. | Differential resistance for both bias polarities and several bath temperatures; comparison with normal-state resistivity. | Agreement with a thermal model and thermoelectric asymmetry supports local heating [56,58]. Compare several contacts to test a spectroscopic origin [57,59]. |
| Resistance plateau on cooling. | Independent variation of excitation and filtering; a second temperature-sensitive observable. | A flat $R(T)$ loses sensitivity. A filtering response alone cannot establish heating [62,63]; independent thermometry can constrain the temperature rise. |

# 9. Conclusions and outlook

The experimental studies considered in this review demonstrate that the minimum temperature of a refrigerator alone is insufficient to characterise its suitability for a particular experiment. The relevant characteristics include the cooling power available under actual operating loads, temperature stability, mechanical and electromagnetic disturbances, and the time available for measurements after thermal equilibration. These parameters should be considered jointly. Mechanical isolation may reduce the cooling power available at the specimen holder, while thermal damping may prolong the initial cooldown.

Effective specimen cooling requires consideration of the entire thermal network, including mounting interfaces, measurement leads and energy transfer between different subsystems within the specimen. Bulk thermal conductivity data cannot substitute for direct thermal characterisation of assembled experimental devices. Electrical connections may provide an efficient cooling path for the electronic subsystem, but may also introduce parasitic heat and electromagnetic disturbances. Thermal anchoring, electrical filtering and radiation shielding therefore represent complementary rather than interchangeable measures.

The interpretation of low-temperature measurements requires identification of the physical subsystem whose temperature is being determined. Even under stationary conditions, the electronic and phonon subsystems may remain out of thermal equilibrium, while local overheating may occur in regions of concentrated power dissipation. Furthermore, external disturbances may modify electronic transport and phase coherence without detectable heating. Under sufficiently nonequilibrium conditions, the electronic energy distribution may not even be adequately described by a single temperature. Table 6 summarises the diagnostic procedures and the limitations of their interpretation. For example, a resistance plateau observed upon cooling may be consistent with either saturation of the electron temperature or continued electron cooling. Distinguishing between these possibilities requires an independent thermometric observable sensitive to the same electronic subsystem.

For a given thermal joint or specimen mount design, repeated measurements of thermal conductance on each of several independently prepared assemblies would help distinguish measurement scatter from assembly-to-assembly variations. Local thermometry during separate modifications of thermal anchoring, electromagnetic filtering and radiation shielding would help quantify the contribution of each measure to specimen cooling.

A promising complementary direction is active on-chip refrigeration, in which the electronic subsystem is cooled below the temperature of the surrounding phonon bath. Hätinen et al. cooled the electrons in an aluminium film from 2.4 to 1.57 K using niobium-based superconducting tunnel junctions [64]. An alternative approach proposed by Autti et al. exploits the adiabatic redistribution of electrons between quantised subbands of a two-dimensional electron gas, theoretically allowing the electron temperature to be reduced by a factor of two in a single cycle [65]. In such systems, weak electron–phonon coupling, which limits conventional specimen thermalisation, becomes advantageous by suppressing heat transfer from the phonon bath to the cooled electrons. These developments further emphasise the importance of local electron thermometry, control of parasitic heat inputs and characterisation of thermal relaxation.

Ultimately, the objective of a low-temperature experiment is not merely to achieve a low refrigerator temperature, but to establish and verify the thermal state of the specimen under the actual measurement conditions.

## Acknowledgements

E. Yu. Beliayev expresses his sincere gratitude to Prof. Yogendra Kumar Mishra and Prof. Horst-Günter Rubahn of the University of Southern Denmark for their continued support in maintaining access to the university’s library and electronic scientific resources. This support has been invaluable in the preparation of the present review and in enabling the continuation of his research activities under difficult circumstances.